\documentclass[twocolumn,english,aps,prx,floatfix,a4paper,superscriptaddress,longbibliography]{revtex4-1} % {revtex4}
\usepackage{amsmath,amssymb,bm,graphicx,mathrsfs,array,float,color}
\usepackage[dvipsnames]{xcolor}
\usepackage[colorlinks,linkcolor=blue,anchorcolor=blue,citecolor=blue,urlcolor=blue]{hyperref}% 参考文献文章标题用斜体（示例格式）；默认 APS longbibliography 为引号
\newcommand{\enquote}[1]{\textit{#1}}
\makeatletter
\def\@bibdataout@aps{%
 \immediate\write\@bibdataout{%
  @CONTROL{%
   apsrev41Control,author="08",editor="1",pages="1",title="0",year="0"%
  }%
 }%
 \if@filesw
  \immediate\write\@auxout{\string\citation{apsrev41Control}}%
 \fi
}%
\makeatother

\begin{document}
	%\linenumbers
	\title{ Topology evolution of electronic band, Fermi surfaces, and superconductivity in RTG via dual control of displacement-field and carrier-density  }
	
	\author{Yongheng Ge} % d202380116@hust.edu.cn
	\affiliation{Wuhan National High Magnetic Field Center $\&$ School of Physics, Huazhong University of Science and Technology, Wuhan 430074, China}
	\author{Xiaoxu Wang} % 2511203992@qq.com
    \affiliation{Wuhan National High Magnetic Field Center $\&$ School of Physics, Huazhong University of Science and Technology, Wuhan 430074, China}
	
	\author{Jinyu Zou$^{*}$}
    \email{jyzou@hust.edu.cn}
	\affiliation{Wuhan National High Magnetic Field Center $\&$ School of Physics, Huazhong University of Science and Technology, Wuhan 430074, China}
	\affiliation{Hubei Fundamental Research Center for Physics, Wuhan 430074, China}	
	\affiliation{Institute for Quantum Science and Engineering, Huazhong University of Science and Technology, Wuhan, 430074, China}
	\author{Gang Xu$^{*}$}
    \email{gangxu@hust.edu.cn}
	\affiliation{Wuhan National High Magnetic Field Center $\&$ School of Physics, Huazhong University of Science and Technology, Wuhan 430074, China}
	\affiliation{Hubei Fundamental Research Center for Physics, Wuhan 430074, China}	
	\affiliation{Institute for Quantum Science and Engineering, Huazhong University of Science and Technology, Wuhan, 430074, China}
	\affiliation{Wuhan Institute of Quantum Technology, Wuhan, 430074, China \\\ }

\begin{abstract}
Rhombohedral tetralayer graphene (RTG) offers a highly tunable platform in which band topology, Fermi-surface reconstruction, and unconventional superconductivity are controlled by displacement field and carrier density. Using a tight-binding model that incorporates trigonal warping, layer-antiferromagnetic order, and intrinsic spin-orbit coupling, we show that the $K$ and $K'$ valleys undergo asynchronous band inversions under an increasing displacement field, leading to three quantum anomalous Hall phases with Chern numbers $C=3$, 4 and 1 successively. The Fermiology evolution in the displacement-field and carrier-density spaces is determined. All three superconducting phases (SC$_1$$-$SC$_3$) are identified near the Lifshitz boundaries, and display distinct Fermi surfaces: single-pocket (SC$_1$), annular (SC$_2$) and three-pocket (SC$_3$), respectively. Energy calculations find that these supconducting phases favor chiral p-wave pairing, leading to the distinct topological superconducting (TSC) BdG Chern numbers $C_{\mathrm{BdG}}=1$, $0$ and $3$, respectively. A further analysis of the BdG pseudospin winding on the Fermi surfaces can interpret the TSC mechanism well. Our results provide a unified description of band evolution, Fermi-surface reconstruction, and TSC states in RTG, laying a foundation  for further regulation of such system.
\end{abstract}

\maketitle

\section{Introduction}
Multilayer graphene hosts a unique layer-dependent flat band~\cite{koshino2009trigonal,zhang2010band,jia2013gap,zhang2025layerflat}, providing an ideal platform for realizing plenty of correlated quantum phases through the control of displacement field and carrier density~\cite{lui2011observation,bao2011stacking,zhang2011experimental,zou2013transport,chittari2019gate,ghazaryan2023multilayer}, including magnetic orders~\cite{weitz2010broken,martin2010local,jung2011lattice,zhang2012distinguishing,freitag2012spontaneously,bao2012evidence,velasco2012transport,shi2020electronic,han2023orbital,zhou2024layer,liu2024spontaneous,auerbach2025isospin,fv52-pd3h,liuwang2025layerqah}, integer and fractional quantum anomalous Hall (QAH) states~\cite{zhang2011spontaneous,chittari2019gate,chen2020tunable,geisenhof2021quantum,winterer2024ferroelectric,han2024correlated,dong2024anomalous,sha2024observation,han2024large,choi2025superconductivity,lu2024fractional,dong2024stability,dong2024qahtheory,liuwang2025layerqah,huang2025fractionalqah}, spin-valley-polarized correlated metals~\cite{zhou2021half,seiler2022quantum,delabarrera2022cascade,zhou2022isospin}, and unconventional superconductivity~\cite{zhou2021superconductivity,zhou2022isospin,zhang2023enhanced,han2025signatures,yang2025impact,choi2025superconductivity,seo2026fieldboosted,kumar2026dualsurface}.
In particular, rhombohedral tetralayer graphene (RTG) exhibits a suitable correlation strength that simultaneously couples the layer, spin and valley degrees of freedom~\cite{ghazaryan2023multilayer,auerbach2025isospin}, giving rise to varieties of quantum phenomena~\cite{liu2024spontaneous,han2025signatures}. Specifically, experiments on RTG have observed the layer antiferromagnetic (LAF) insulating state at charge neutrality, and QAH states at displacement fields exceeding $0.1~{\rm V/nm}$~\cite{liu2024spontaneous,fv52-pd3h,auerbach2025isospin,sha2024observation}. By increasing the displacement field, the system evolves into a layer-polarized insulating (LPI) state in which the pronounced trigonal warping and enhanced Van Hove singularities emerge~\cite{liu2024spontaneous,sha2024observation,feng2026quantum}. 
More interestingly, experiments have identified three distinct superconducting regions (SC$_1$$-$SC$_3$) by tuning the carrier density within LPI state~\cite{zhou2021superconductivity,han2025signatures}. Through the anomalous Hall signals and magnetic hysteresis measurements, Han et al.~\cite{han2025signatures} found the breaking of time-reversal symmetry in SC$_1$ and SC$_2$, which are associated with strongly spin- and valley-polarized parent states, inspiring theoretic works that propose unconventional pairing mechanisms for chiral topological superconductivity (TSC)~\cite{ghazaryan2023multilayer,parra2025band,PhysRevB.111.174523,yang2025topological,geier2024chiral,qin2024chiral,christos2026finite}. In contrast, the properties of SC$_3$ remain poorly characterized and require more investigation.

Despite these compelling findings, two important questions remain unclear. First, existing studies on the electric band topology of RTG predominantly rely on low-energy k$\cdot$p models restricted to a single valley, which predict QAH states with Chern number $C = 3$ and $4$ \cite{ liuwang2025layerqah,PhysRevLett.106.156801,hdjb-6tl4,feng2026quantum}. However, these researches neglect either the trigonal warping effect or inter-valley competition between the $K$ and $K'$ valleys—both are essential for a complete characterization of the band topology. Therefore, a comprehensive description of the topological properties for the whole system, and a systematic investigation of how the total Chern number evolves under varying displacement fields are demanded. Second, the Fermiology study of the emergent superconducting states remains inconclusive~\cite{kalantre2026fermiology,zhao2026magnetic}. Especially in SC$_2$ and SC$_3$ phase, the number and geometry of the Fermi surface remain controversial. This issue is particularly important because the topology of a superconducting state is closely related to the topology of its underlying Fermi surfaces. 
Accordingly, fully describing the band topology of RTG, elucidating how the displacement field and carrier density jointly reconstruct the Fermi surface and influence the superconducting phases, is essential to systematically understand the varieties of quantum phases in RTG.

In this work, we systematically investigate the displacement-field-driven topology evolution of the $K$ and $K'$ valleys in RTG using Slater--Koster tight-binding model, which also captures the trigonal warping ef very well.
As the displacement field increases, asynchronous band inversions occur in the $K$ and $K'$ valleys, leading to the successive emergence of QAH phases with Chern numbers  $C=3$, 4 and 1.
By calibrating the displacement-field scale against the experimentally observed gap evolution, we construct the Fermiology diagram in the displacement-field and carrier-density spaces. 
Comparison with the experimental superconducting phase diagram reveals that the three superconducting regions lie near the Lifshitz transition boundaries, where the saddle points contribute the enhanced density of states. The corresponding Fermi surfaces are identified as single-pocket (SC$_1$), annular (SC$_2$), and three-pocket (SC$_3$), respectively. The energetic calculations indicate that the single-pocket and annular Fermi surfaces favor the valley-centered chiral p-wave pairing, whereas the 
three-pocket Fermi surface in SC$_3$ favors the pocket-centered chiral p-wave pairing. These unconventional pairings give rise to the distinct TCS phases, characterized by BdG Chern numbers $C_{\rm BdG}=1$, $0$ and $C_{\rm BdG}=3$, respectively.
Finally, the topological phase transitions between these TSC states are further elucidated through the winding of the BdG pseudospin texture associated with Fermi-surface reconstruction.

The remainder of this paper is organized as follows. Section II introduces the full-lattice Slater-Koster tight-binding Hamiltonian with layer-antiferromagnetic order and intrinsic spin-orbit coupling, and analyzes the displacement-field-driven band evolution and Chern-number transitions. Section III maps the carrier-density--displacement-field phase diagram in the LPI regime, identifies the Lifshitz transitions that reconstruct the Fermi surface into single-pocket, annular, and three-pocket geometries, and compares these boundaries with the experimentally observed superconducting regions. Section IV develops the finite-momentum BdG description of chiral p-wave  superconductivity on these reconstructed Fermi surfaces, discusses the valley-centered and pocket-resolved pairing channels, and interprets the resulting BdG Chern numbers through the winding of the BdG pseudovector texture. Section V summarizes the main results and discusses their implications. Additional results on the normal-state band evolution and the comparison between valley-centered  and pocket-centered  pairing are provided in the Appendix.

\section{Displacement-field-driven band evolution and topological phase transitions}
%The lattice structure of ABCA-stacked RTG is illustrated in Fig.~\ref{fig1}(a), where the red and blue spheres represent the A and B sites of different layers, respectively. 
%To describe displacement-field-driven band inversions in different spin--valley sectors, it is essential to fully account for trigonal warping, together with the experimentally supported layer-antiferromagnetic (LAF) order and intrinsic Kane--Mele spin--orbit coupling.

\subsection{Slater-Koster tight-binding Hamiltonian}
\begin{figure}[htp!]
	\centerline{\includegraphics[width = 0.9\linewidth]{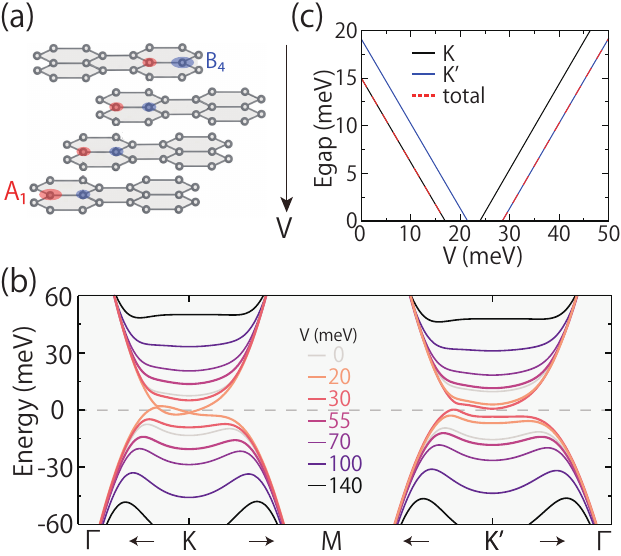}}
	\caption{ \label{fig1}
		Band evolution with displacement field in rhombohedral tetralayer graphene.
		(a) Schematic structure of ABC-stacked tetralayer graphene under a vertical displacement field. The outer-layer low-energy sublattices $A_1$ and $B_4$ are highlighted.
		(b) Band evolution near the $K$ and $K'$ valleys for representative values of the displacement field potential $V$, calculated from the full-lattice tight-binding Hamiltonian.
		(c) Direct gaps near the $K$ and $K'$ valleys and the global bulk gap as functions of $V$. The valley gaps close and reopen at different values of $V$, reflecting the trigonal-warping-induced asynchronous band evolution.
	}
\end{figure}
The lattice structure of ABCA-stacked RTG is illustrated in Fig.~\ref{fig1}(a), where the red and blue spheres represent the A and B sites of different layers, respectively. The low-energy electronic states are predominantly derived from the carbon $p_z$ orbitals. To accurately capture the trigonal-warping effects arising from long-range hoppings, we employ a full-lattice Slater--Koster tight-binding model, which provides a unified and explicit description of hopping between $p_z$ orbitals with different bond lengths and orientations. In the sublattice-layer basis $\left( B_1,A_1,B_2,A_2,B_3,A_3,B_4,A_4 \right)$, the Hamiltonian is
\begin{equation}
	H_{\mathrm{RTG}} = 	\sum_{ij,s} t_{ij}c_{is}^{\dagger}c_{js},
\end{equation}
where $c_{is}^{\dagger}$ creates an electron with spin $s$ on carbon site $i$, and $s=+1$ ($-1$) stands for spin up (down). The hopping matrix elements are parameterized using a continuous Slater-Koster formalism~\cite{doi:10.1021/acs.nanolett.9b05117}, defined as
\begin{equation}
	t_{ij} 	= \begin{cases}
		\varepsilon_0, & i=j, \\[3pt]
		v_{\pi}(d_{ij})\sin^2\theta_{ij} + v_{\sigma}(d_{ij})\cos^2\theta_{ij}, & i\neq j,
	\end{cases}
	\label{eq:tij}
\end{equation}
where $\varepsilon_0$ is the onsite energy, $d_{ij}=|\mathbf r_i-\mathbf r_j|$ is the distance between the two carbon sites, and $\theta_{ij}$ is the angle between the bond vector $\mathbf r_i-\mathbf r_j$ and the out-of-plane direction. $v_{\pi}(d_{ij})$ and $v_{\sigma}(d_{ij})$ are the distance-dependent Slater-Koster parameters for $\pi$- and $\sigma$-bond channels~\cite{doi:10.1021/acs.nanolett.9b05117}, with the relative weight determined by the angular factors $\sin^2\theta_{ij}$ and $\cos^2\theta_{ij}$, respectively. 
%The distance-dependent hopping amplitudes are parameterized as
% \begin{equation}
% 	v_{\mu}(d) = v_{\mu}^{0} \exp\left[ q_{\mu}\left(1-\frac{d}{a_{\mu}}\right) \right]
% 	*\frac{1}{1+\exp[(d-r_c)/l_c]}
% \end{equation}
% $v_{\mu}^{0}$ sets the characteristic hopping energy in the $\mu$-bond channel, $a_{\mu}$ is the corresponding reference bond length, and the dimensionless parameter $q_{\mu}$ controls the exponential decay of the hopping with distance. The parameter $r_c$ sets the center of the real-space cutoff, while $l_c$ determines the width over which the hopping is smoothly suppressed.

The layer dependent spin splitting and Kane-Mele SOC are then introduced to describe the interaction induced LAF state of RTG, as~\cite{auerbach2025isospin,fv52-pd3h, feng2026quantum,han2024large}:
\begin{equation}
	H_{\mathrm{LAF}} = 	\lambda_{\mathrm{LAF}} \sigma_z\otimes \Lambda_{\mathrm{LAF}},
\end{equation}
and
\begin{equation}
	H_{\mathrm{SO}}	= i\lambda_{\mathrm{SO}} \sum_{\langle\langle i,j\rangle\rangle,s} \nu_{ij} s c_{is}^{\dagger}c_{js},
\end{equation}
where $\sigma_z$ is the Pauli matrix acting on the spin space, $\Lambda_{\mathrm{LAF}} =\mathrm{diag} \left(0,+1,0,0,0,0,-1,0\right)$ acting on the sublattice-layer space corresponds to the antiferromagnetic exchange field on the outer-layer non-dimer sublattices $A_1$ and $B_4$. 
$\lambda_{\mathrm{LAF}}$ denotes the strength of the LAF order. The parameter $\lambda_{\mathrm{SO}}$ denotes the SOC strength, while $\nu_{ij}=\pm1$ is determined by the chirality of the in plane second-neighbor hopping path. 
Recent experiments suggest an SOC energy scale ranging from $0.12$ to $0.4~{\rm meV}$ in RTG~\cite{auerbach2025isospin}. Without loss of generality, we use $\lambda_{\mathrm{LAF}}=11.5~{\rm meV}$ and $\lambda_{\mathrm{SO}}=0.21~{\rm meV}$ in the following calculations.

To describe the displacement-field-driven band evolution of RTG, we introduce a layer-dependent electrostatic potential,
\begin{equation}
	H_D(V) = V \left[ \sigma_0 \otimes \mathrm{diag}\left(-\frac{1}{2}, -\frac{1}{2}, -\frac{1}{6}, -\frac{1}{6}, \frac{1}{6}, \frac{1}{6}, \frac{1}{2}, \frac{1}{2}\right) \right].
\end{equation}
In the following, we solve the full Hamiltonian $H_0(\mathbf k,V)=H_{\mathrm{RTG}}(\mathbf k)+H_{\mathrm{LAF}}(\mathbf k)+H_{\mathrm{SO}}(\mathbf k)+H_D(V)$ to investigate the band evolution and topology tuned by the displacement field.

\begin{figure}[htp!]
	{\includegraphics[clip,width=8.2cm]{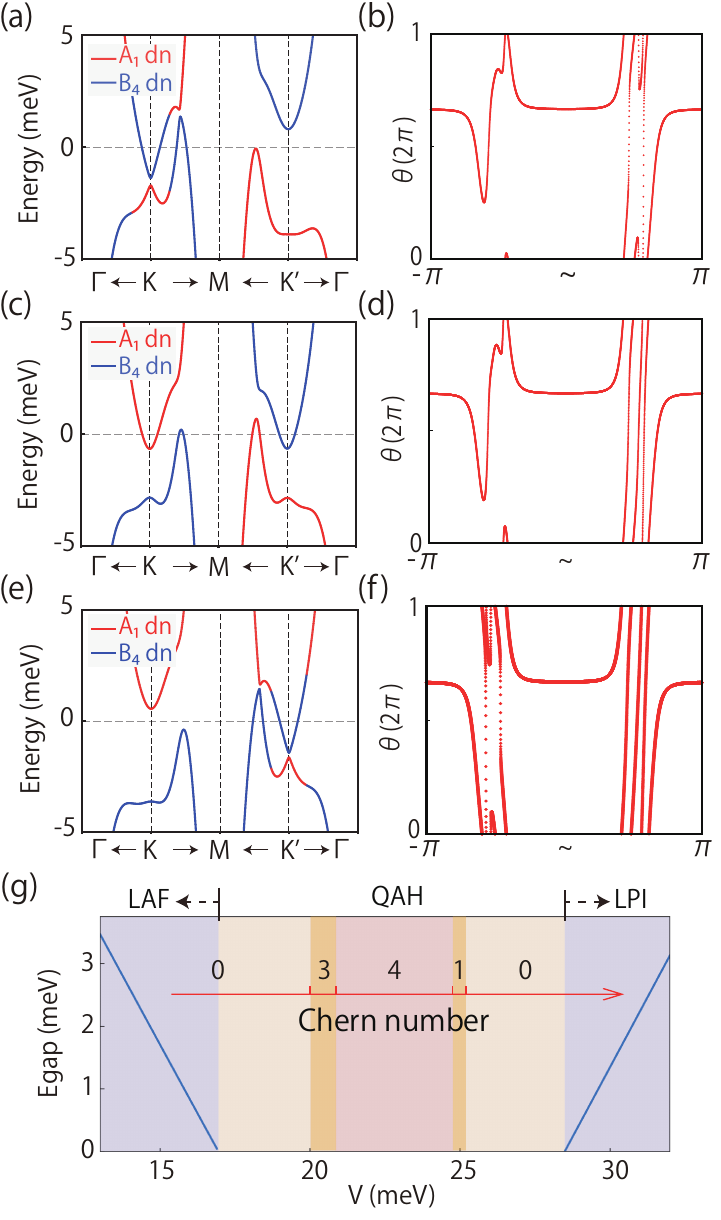}}	
	\caption{\label{fig2}
		Wilson-loop characterization of the displacement-field-driven normal-state topological transitions.
		(a,c,e) Spin- and layer-resolved low-energy band structures for representative values of the displacement field potential $V$ across the asynchronous gap-closing regime. The red and blue curves denote the dominant $A_1\downarrow$ and $B_4\downarrow$ components, respectively.
		(b,d,f) Corresponding Wilson-loop spectra, shown as phases $\theta/(2\pi)$. As $V$ increases, the Wilson-loop winding changes step by step, reflecting the successive band inversions induced by trigonal warping near the $K$ and $K'$ valleys. (g) Summary of the bulk gap evolution and the associated normal-state Chern-number sequence, showing the emergence of varieties of QAH states.}
\end{figure}

\subsection{Band evolution and Chern topological phase}
The band evolution near the $K$ and $K'$ valleys is presented in Fig.~\ref{fig1}(b). The two valleys exhibit distinct asymmetry and undergo non-synchronous gap closing and reopening as $V$ increases. The detailed spin- and layer-resolved band structures are shown in Fig.~\ref{sfig1}. We further extract the direct band gaps at the $K$ and $K'$ valleys, as well as the global bulk gap, as functions of $V$, plotted in Fig.~\ref{fig1}(c). This reveals three distinct electronic regimes: a low-field LAF insulating phase, an intermediate metallic phase, and a high-field LPI phase. In the metallic regime, the valence and conduction bands remain well separated—ensuring that the Chern number remains rigorously defined for each isolated band. To track the topological evolution, we compute the valley-resolved Chern numbers, as summarized in Table~\ref{tab:chern_evolution}.

\begin{table}[!h]
	\caption{
	    Valley-resolved Chern-number evolution as a function of the gate-induced potential $V$.
		The total Chern number is obtained by summing over the four spin-valley sectors.
		The last column also lists the valley-resolved Chern numbers $(C_K,C_{K'})$.
	}
	\label{tab:chern_evolution}
	\begin{ruledtabular}
		\begin{tabular}{c c c c c c}
			$V$ (meV) 
			& $K\downarrow$ 
			& $K'\downarrow$ 
			& $K\uparrow$ 
			& $K'\uparrow$ 
			& $C~(C_K,C_{K'})$ \\
			\hline
 $0$--$20.1$ & $-2$ & $2$ & $2$ & $-2$ & $0~(0,0)$ \\
 $20.1$--$20.85$ & $1$ & $2$ & $2$ & $-2$ & $3~(3,0)$ \\
 $20.85$--$24.8$ & $2$ & $2$ & $2$ & $-2$ & $4~(4,0)$ \\
 $24.8$--$25.2$ & $2$ & $-1$ & $2$ & $-2$ & $1~(4,-3)$ \\
 $>25.2$ & $2$	& $-2$ & $2$ & $-2$ & $0~(4,-4)$ \\
		\end{tabular}
	\end{ruledtabular}
\end{table}

\begin{figure*}[!t]
	\centering
	\includegraphics[clip,width=0.9\linewidth]{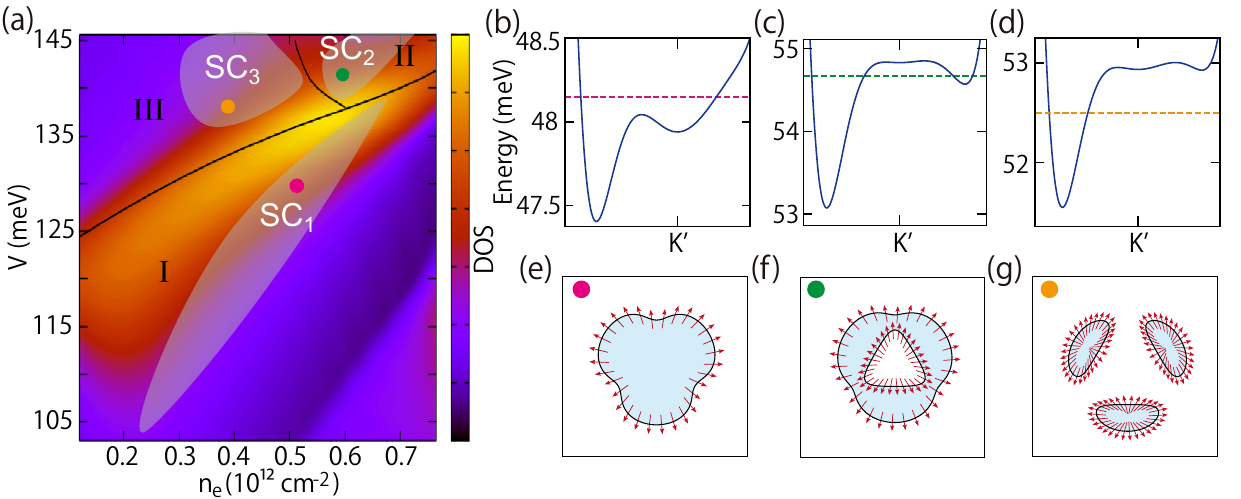}
	\caption{\label{fig3}
		Lifshitz transitions and Fermi-surface reconstruction in the layer-polarized insulating regime.
		(a) Phase diagram in the carrier density and displacement field space. The color scale represents the density of states, while the black solid lines denote Lifshitz transition boundaries separating distinct Fermi-surface topologies. The gray shaded regions indicate the experimentally observed superconducting domes~\cite{han2025signatures}, labeled as SC$_1$, SC$_2$, and SC$_3$. The colored points I, II, and III mark representative parameter choices used in the following panels.
		(b--d) Low-energy band dispersion near the $K'$ valley at $V=128, 142, 137~\mathrm{meV}$, respectively. The dashed horizontal line indicates the selected Fermi level.
		(e--g) Fermi-surface geometries associated with the selected points in (a), displaying single-pocket, annular, and three-pocket Fermi surfaces, respectively.
	}
\end{figure*}

Tracing the evolution of band topology in detail, we first focus on the $K$ valley. For $V<20.1~{\rm meV}$, the system resides in the LAF regime, characterized by vanishing valley Chern numbers ($C_K=C_{K'}=0$) and a topologically trivial total state ($C=0$). As $V$ crosses $20.1~{\rm meV}$, the trigonal warping bands will close the gap at the three $C_3$-symmetry-related off-center points and reopen within the $K\downarrow$ sector [Fig.~\ref{sfig1}(c)]. This exchange of $A_1$- and $B_4$-dominated band characters induces three simultaneous band inversions, elevating the $K$-valley Chern number to $C_K=3$. Because the $K'$ valley remains topologically trivial at this stage, the total Chern number evaluates to $C=3$, confirmed by the band structure and Wilson-loop calculation at the representative field $V=20.5~{\rm meV}$, as shown in Figs.~\ref{fig2}(a) and~\ref{fig2}(b). Upon exceeding the next critical threshold of $20.85~{\rm meV}$, an additional band inversion occurs at the $K$ point, leading to $C_K=4$ and total Chern number $C=4$, as confirmed by the calculations with $V=21~{\rm meV}$ [Figs.~\ref{fig2}(c) and~\ref{fig2}(d)].

In contrast, the analogous topological transitions in the $K'$ valley necessitate a substantially stronger displacement field. The $K'$ valley preserves its trivial topology ($C_{K'}=0$) until $V$ reaches $24.8~{\rm meV}$. Beyond this threshold, the three $C_3$-related off-center crossings in the $K'\downarrow$ sector undergo band inversion [Fig.~\ref{sfig1}(f)], contributing $C_{K'}=-3$. Combined with $C_K=4$, the total Chern number becomes $C=1$, as confirmed by the calculation with $V=25~{\rm meV}$ [Fig.~\ref{fig2}(e) and~\ref{fig2}(f)]. The final band inversion happens at $K'$ point upon $V=25.2~{\rm meV}$ and changes $C_{K'}$ to $-4$, which fully compensates the $K$-valley contribution and drives the transition to the topologically trivial state ($C=0$).

By synthesizing these valley-resolved evolutions, the total Chern number $C=C_K+C_{K'}$ follows the stepwise sequence
\begin{equation}
	C=0\rightarrow3\rightarrow4\rightarrow1\rightarrow0,
\end{equation}
as mapped out in Fig.~\ref{fig2}(g) and summarized in Table~\ref{tab:chern_evolution}.
These results demonstrate that the interplay among trigonal warping, LAF order, SOC, and the displacement field produces a sequence of asynchronous valley-resolved band inversions, giving rise to varieties of QAH states.
%Furthermore, a larger SOC strength would enhance the valley-gap asymmetry and separate the critical displacement fields of the two valleys even further.
%Consequently, if the $K$-valley gap undergoes inversion while the $K'$ valley and the global bulk spectrum remain fully gapped, the resulting finite-Chern-number insulating phase would exhibit a quantum anomalous Hall (QAH) effect.

\section{Lifshitz transitions and Fermi-surface reconstruction}
In the high-field doped LPI regime, the low-energy Fermiology of RTG undergoes pronounced reconstruction, giving rise to van Hove singularities and a sequence of Lifshitz transitions. Since the experimentally observed superconducting regions occur in the same displacement-field and carrier-density parameter space, resolving the underlying normal-state Fermiology is an essential step toward understanding the superconducting phases.
\subsection{Fermiology evolution in the displacement-field and carrier-density spaces}
%In the LPI regime, the interplay between the displacement field and trigonal warping strongly reconstructs the low-energy band dispersion. As the carrier density is varied, the shape, number, and connectivity of the Fermi pockets change, driving a sequence of Lifshitz transitions. 
By tracking these Fermi surface reconstructions, we map out the phase diagram in the carrier density and displacement field space, as presented in Fig.~\ref{fig3}(a). The color scale encodes the density of states, and the black solid lines delineate the principal Lifshitz-transition boundaries (minor topological fluctuations strictly confined to the saddle points are omitted for clarity). At high displacement fields, this phase diagram is dominated by three characteristic Fermi-surface topologies: single-pocket, annular, and three-pocket configurations.

To illustrate these distinct states, we examine three representative points from the phase diagram. The low-energy dispersion for region I [magenta point, Fig.~\ref{fig3}(a)] is shown in Fig.~\ref{fig3}(b). At the indicated chemical potential (magenta dashed line), the Fermi surface consists of a simple single pocket centered at the $K'$ valley [Fig.~\ref{fig3}(e)]. 

As the displacement field increases, the trigonal-warping-induced deformation of the low-energy bands becomes progressively more pronounced. This strong band distortion is evidenced by the dispersions in Figs.~\ref{fig3}(c) and~\ref{fig3}(d), which correspond to regions II (green point) and III (orange point), respectively. At these specified chemical potentials, the reconstructed bands yield an annular Fermi sea in region II [Fig.~\ref{fig3}(f)] and three disconnected pockets in region III [Fig.~\ref{fig3}(g)]. Tuning the chemical potential across these regimes changes the number and connectivity of the Fermi contours, thereby producing the Lifshitz transitions that partition the phase diagram. Near the associated saddle points, these reconstructions are accompanied by an enhanced density of states.

\subsection{Relation to experimentally observed superconducting regions}
Recent transport measurements on RTG have identified three distinct superconducting regions at high displacement fields~\cite{han2025signatures}. To compare our calculated Lifshitz phase diagram with these empirical observations, we map the experimental data onto our theoretical parameter plane. Specifically, we convert the experimentally applied displacement field $D_{\rm exp}$ into the effective displacement field potential $V$ through the phenomenological relation $V=\alpha D_{\rm exp}$, where the conversion factor $\alpha$ is determined separately in the low- and high-field regimes.

Experimentally, the bulk gap varies approximately linearly with the applied displacement field on both sides of the LAF--LPI transition~\cite{liu2024spontaneous}. Nevertheless, its variation with displacement field is weaker in the LPI regime than in the LAF regime. We therefore use a piecewise conversion factor: $\alpha_{\rm LAF}=169.66~{\rm meV}/({\rm V\,nm}^{-1})$ for $V<16.95~{\rm meV}$ and $\alpha_{\rm LPI}=114.675~{\rm meV}/({\rm V\,nm}^{-1})$ for $V>28.5~{\rm meV}$. The intermediate regime corresponds to the topological gap-closing transition region, which is separated from the high-field superconducting states studied here.

Using this conversion, we overlay the empirical superconducting domes onto our calculated phase diagram. As shown in Fig.~\ref{fig3}(a), 
the superconducting phases occur predominantly near the calculated Lifshitz-transition boundaries and high-density-of-states regions. This correspondence suggests that Fermi-surface reconstruction plays an important role in shaping the superconducting phase diagram of RTG. Near a Lifshitz transition, changes in the number, geometry, and connectivity of the Fermi pockets modify the phase space available for Cooper pairing and constrain the possible center-of-mass pairing momenta, while the enhanced density of states near saddle points can further strengthen the pairing instability. These observations motivate us to examine how the topology of Fermi surfaces influence not only the pairing structure but also the topology of the resulting superconducting state.

%these superconducting phases emerge primarily in the vicinity of the calculated Lifshitz-transition boundaries and high-DOS regions. This remarkable correspondence strongly suggests that the low-energy Fermi-surface reconstruction fundamentally dictates the superconducting phase diagram of RTG. It influences the pairing instability through two complementary mechanisms: (i) changes in the geometry and connectivity of the Fermi surface redefine the available phase space and the momentum-space structure of the Cooper-pairing channels; and (ii) as the chemical potential approaches a saddle point, the diverging density of states directly enhances the tendency toward superconductivity. Motivated by this intimate connection, we next investigate whether the representative single-pocket, annular, and three-pocket Fermi surfaces host distinct topological superconducting phases.

\section{Topological superconductivity on reconstructed Fermi surfaces}
%\textcolor{red}{In the high-field LPI regime of RTG, the low-energy carriers are strongly spin polarized and concentrated near the $K'$ valley, providing a natural setting for intravalley equal-spin finite-momentum pairing. }

% Motivated by proposals of chiral $p$-wave superconductivity in RTG, we consider the same chiral $p_x+ip_y$ pairing symmetry on the representative single-pocket, annular, and three-pocket Fermi surfaces identified above, and adopt the corresponding finite-omentum pairing centers and examine how the distinct Fermi-surface geometry and connectivity modify the resulting BdG topology.

\subsection{Pairing on connected Fermi surfaces}
Although the single-pocket and annular regimes have different Fermi-contour topologies, both are centered around the same $K'$ valley and can be described by a single intravalley pairing channel. Therefore, we define the Cooper-pair center-of-mass momentum as $\mathbf{Q}=2\mathbf{K}'$. In the corresponding Nambu basis $\Psi_{\mathbf k} = \left( c_{\mathbf k+\mathbf Q/2}, c^{\dagger}_{-\mathbf k+\mathbf Q/2} \right)^T$, the finite-momentum BdG Hamiltonian is written as
\begin{equation}
	H_{\mathrm{BdG}}(\mathbf k)
	=	\begin{pmatrix}
		H_0(\mathbf k+\mathbf Q/2)-\mu & \Delta(\mathbf Q/2)		\\
		\Delta^{\dagger}(\mathbf Q/2) & -H_0^{*}(-\mathbf k+\mathbf Q/2)+\mu
	\end{pmatrix},
	\label{eq}
\end{equation}
where $H_0(\mathbf k)$ is the normal-state Hamiltonian defined above and $\mu$ is the chemical potential.

\begin{figure}[!t]
	{\includegraphics[clip,width=8.2cm]{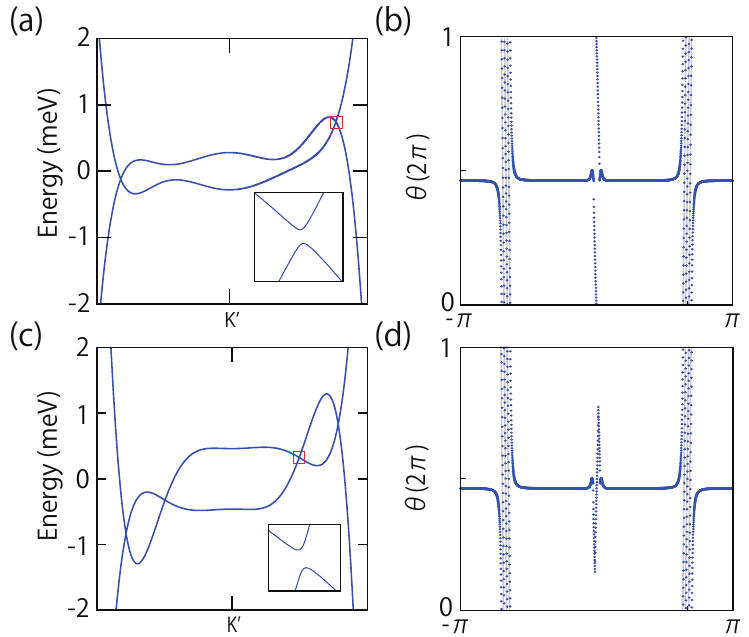}}
	\caption{\label{fig4}
		BdG spectra and Wilson-loop characterization of finite-momentum superconducting states on reconstructed Fermi surfaces.
		(a,c) Quasiparticle spectra obtained from the finite-momentum-pairing BdG Hamiltonian for the single-pocket and annular Fermi surfaces shown in Fig.~\ref{fig3}, respectively.
		(b,d) Corresponding Wilson-loop phases $\theta/(2\pi)$ for the occupied BdG bands.
		The parameters are $(a,b)$ $V=128~\mathrm{meV}$ and $\mu=48.2~\mathrm{meV}$, $(c,d)$ $V=141.8~\mathrm{meV}$ and $\mu=54.7~\mathrm{meV}$.
		These cases correspond to superconducting states formed on the representative reconstructed Fermi surfaces shown in Fig.~\ref{fig3}.
%		The insets in (a) and (c) schematically indicate the corresponding Fermi-surface geometries and pairing regions.
	}
\end{figure}
%\begin{figure}[!t]
%	{\includegraphics[clip,width=8.2cm]{fig4.pdf}}
%	\caption{\label{fig4}
%		BdG spectra and Wilson-loop characterization of finite-momentum superconducting states on reconstructed Fermi surfaces.
%		(a,c,e) Quasiparticle spectra obtained from the finite-momentum-pairing BdG Hamiltonian for three representative Fermi-surface regimes.
%		(b,d,f) Corresponding Wilson-loop phases $\theta/(2\pi)$ for the occupied BdG bands.
%		The parameters are $(a,b)$ $V=128~\mathrm{meV}$ and $\mu=48.2~\mathrm{meV}$, $(c,d)$ $V=141.8~\mathrm{meV}$ and $\mu=54.7~\mathrm{meV}$, and $(e,f)$ $V=141.8~\mathrm{meV}$ and $\mu=54.37~\mathrm{meV}$.
%		These cases correspond to superconducting states formed on the representative reconstructed Fermi surfaces shown in Fig.~\ref{fig3}.
%		The insets in (a), (c), and (e) schematically indicate the corresponding Fermi-surface geometries and pairing regions.
%		In the three-pocket regime, the disconnected pockets provide three finite-momentum pairing channels, giving rise to a high-Chern-number topological superconducting phase with $C_{\mathrm{BdG}}=3$.
%	}
%\end{figure}

Motivated by the signatures of time-reversal symmetry breaking and previous theoretical proposals of chiral $p$-wave pairing in the RTG superconducting regime~\cite{ghazaryan2023multilayer,PhysRevB.111.174523,parra2025band,fcdc-9lm3}, we consider chiral $p$-wave superconductivity as a candidate pairing state, whose BdG spectral energy is lower than that of the $s$-wave state at a fixed pairing amplitude (Table \ref{tab:energy-difference}). Since the relevant low-energy states are dominated by the spin-down sector, we express the pairing matrix as
\begin{equation}
	\Delta(\mathbf k) = \Delta_0 (k_x+i k_y) P_{\mathrm{dn}}\otimes I_{\mathrm{orb}},
\end{equation}
where $\Delta_0$ is the pairing amplitude, $ P_{\mathrm{dn}} = \frac{s_0-s_z}{2} $ projects onto the spin-down sector, and $I_{\mathrm{orb}}$ is the identity matrix in the orbital and layer-sublattice space. The factor $k_x+i k_y$ describes the chiral $p+ip$ pairing texture around the $K'$ valley.
 
We first calculate the single-pocket regime (SC$_1$) by taking the representative parameters $V=128~{\rm meV}$ and $\mu=48.2~{\rm meV}$ according to experiments. The BdG spectrum with pairing amplitude $\Delta_0=0.5~{\rm meV}$ has been shown in Fig.~\ref{fig4}(a), which exhibits a Bogoliubov Fermi surface with a finite residual density of states.
Nevertheless, the BdG band manifolds remain separated by a finite direct gap at all momenta, allowing the Wilson loop of the lower BdG manifold to be well defined. The resulting Wilson-loop phases are shown in Fig.~\ref{fig4}(b). The pronounced phase flows on the left- and right-hand sides originate from the opposite valley-Chern contributions inherited from the $K$ and $K'$ valleys of the underlying LPI state, which precisely cancel each other. After this cancellation, one uncompensated Wilson-loop winding remains, yielding $C_{\mathrm{BdG}}=1$. 

In the annular Fermi-surface regime (SC$_2$),we take parameters $V=141.8~{\rm meV}$, $\mu=54.7~{\rm meV}$ and $\Delta_0=0.5~{\rm meV}$, and the BdG spectrum exhibits a similar Bogoliubov Fermi surface, as shown in Fig.~\ref{fig4}(c). However, the resulting Wilson-loop winding yields $C_{\mathrm{BdG}}=0$.

\begin{table}[htbp]
    \centering
    \caption{
        Comparison of BdG spectral energies for different pairing
        configurations at a fixed pairing amplitude.
        All energies are expressed in meV and referenced to the spin-singlet $s$-wave state. $E_{p+ip}$ denotes the valley-centered chiral p-wave pairing, while $E_{p+ip}^{*}$ denotes the pocket-centered chiral p-wave pairing for the three-pocket Fermi surface in SC$_3$. 
    }
    \label{tab:energy-difference}
    \begin{ruledtabular}
    \begin{tabular}{lccccc}
        State & $N_{\mathrm{FS}}$
              & $E_s$ 
              & $E_{p+ip}$ 
              & $E_{p+ip}^{*}$ 
              & $E_{gap}$ 
            \\
        \hline
        SC$_1$ & 1 & $0$ & $-4.6\times10^{-4}$ & --- & $2.7\times10^{-2}$ \\
        SC$_2$ & 2 & $0$ & $-7.5\times10^{-4}$ & --- & $1\times10^{-2}$ \\
        SC$_3$ & 3 & $0$ & $+7.7\times10^{-1}$
                       & $-1.9\times10^{-1}$  & $1.2\times10^{-3}$\\
    \end{tabular}
    \end{ruledtabular}
\end{table}

\subsection{Three-pocket regime and high-Chern-number superconductivity}
The disconnected Fermi surfaces in the three-pocket regime (SC$_3$) provide two possible finite-momentum pairing channels, one is the valley-centered pairing, the other one is the pocket-centered pairing, i.e., the superconducting pairing occurs inside each electronic pocket.  If a valley-centered pairing channel at $K'$ is imposed, with center-of-mass momentum $\mathbf Q=2\mathbf K'$, the resulting BdG spectrum and Wilson-loop phases are shown in Fig.~\ref{sfig2}(a,b). The result is qualitatively similar to that of the annular Fermi-surface regime and exhibits no net Wilson-loop winding.

The pocket-centered pairing channel is energetically favored, as quantified in Table \ref{tab:energy-difference}. This preference arises because the three pockets are well separated in momentum space, inter-valley scattering requires a relatively large momentum transfer, and is therefore expected to be weaker than intra-valley (pocket-centered pairing) processes.  We therefore take the three pocket centers $\mathbf K'_i$ ($i=1,2,3$) as the respective intra-pocket pairing centers, with Cooper-pair center-of-mass momenta $\mathbf Q_i=2\mathbf K'_i$ related by $C_3$ rotational symmetry.

Following the extended-pairing construction, we retain the simultaneous coupling of a particle state at $\mathbf k$ to the three hole states at $\bar{\mathbf k}_i = \mathbf Q_i-\mathbf k$. We introduce the extended Nambu spinor 
\begin{equation}
	\Psi_{\mathbf k} = \left( \mathbf c_{\mathbf k},
	\mathbf c_{\bar{\mathbf k}_1}^{\dagger},
	\mathbf c_{\bar{\mathbf k}_2}^{\dagger},
	\mathbf c_{\bar{\mathbf k}_3}^{\dagger}
	\right)^T,
	\label{eq:three_pocket_nambu}
\end{equation}
where $\mathbf c_{\mathbf k}$ is the multicomponent electron operator in the spin and layer sublattice space. The corresponding effective pocket-centered BdG Hamiltonian is
\begin{equation}
	\mathcal H_{\mathrm{BdG}}^{(3)}(\mathbf k)=
	\begin{pmatrix}
		h(\mathbf k) & \Delta_1(\bar{\mathbf k}_1)	& \Delta_2(\bar{\mathbf k}_2) &	\Delta_3(\bar{\mathbf k}_3) \\		\Delta_1^{\dagger}(\bar{\mathbf k}_1) & -h^{*}(\bar{\mathbf k}_1) & 0 &	0 \\
		\Delta_2^{\dagger}(\bar{\mathbf k}_2) & 0 & -h^{*}(\bar{\mathbf k}_2) & 0 \\
		\Delta_3^{\dagger}(\bar{\mathbf k}_3) & 0 & 0 & -h^{*}(\bar{\mathbf k}_3)
	\end{pmatrix},
	\label{eq:three_pocket_bdg}
\end{equation}
where $h(\mathbf k) = H_0(\mathbf k)-\mu I$ is the normal-state Hamiltonian measured relative to the chemical potential. The vanishing off-diagonal elements in the hole sector indicate that direct mixing between different hole channels is neglected. Nevertheless, the three pairing channels remain coherently coupled through the common particle sector.

\begin{figure}[!t]
	{\includegraphics[clip,width=8.2cm]{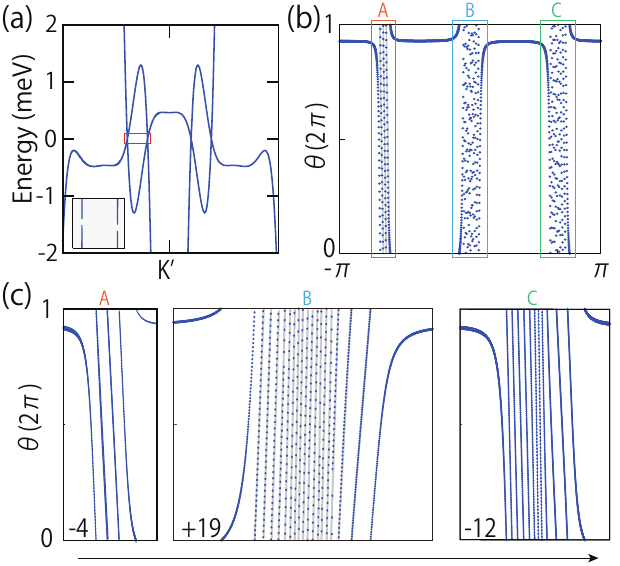}}
	\caption{\label{fig5}
	High Chern number TSC state in the three-pocket regime. (a) BdG quasiparticle spectrum of the pocket-centered multi-$\mathbf Q$ state with chiral $p_x+ip_y$ pairing, calculated at $V=141.8~\mathrm{meV}$, $\mu=54.37~\mathrm{meV}$, and $\Delta_0=0.1~\mathrm{meV}$.
	(b) Corresponding Wilson-loop phases $\theta/(2\pi)$ for the occupied BdG bands.
	(c) Enlarged views of regions A, B, and C marked by the colored boxes in (b), resolving signed winding contributions of $-4$, $+19$, and $-12$, respectively. The disconnected pockets provide three finite-momentum pairing channels, giving rise to a high-Chern-number topological superconducting phase with $C_{\mathrm{BdG}}=3$.
	}
\end{figure}

We take the same spin-polarized chiral $p_x+ip_y$ pairing texture in the three $C_3$-related channels,
\begin{equation}
	\Delta_i(\bar{\mathbf k}_i) = \Delta_0 \left[ \bar{\mathbf k}_{ix} + i\bar{\mathbf k}_{iy} \right] P_{\mathrm{dn}}\otimes I_{\mathrm{orb}}
\end{equation}
where $i=1,2,3$, $P_{\mathrm{dn}}= (s_0-s_z)/2$ projects onto the spin-down sector, and $I_{\mathrm{orb}}$ is the identity matrix in the layer-sublattice space. The pairing function obeys $\Delta_i(\mathbf Q_i-\mathbf k)=-\Delta_i(\mathbf k)$, as required for equal-spin odd-parity pairing. We choose the same pairing amplitude and chirality for all three channels, consistent with their $C_3$ relation.

The resulting pocket-centered BdG spectrum is shown in Fig.~\ref{fig5}(a), with $\Delta_0=0.1~{\rm meV}$. The Wilson loop calculation yields $C_{\mathrm{BdG}}=3$, as shown in Fig.~\ref{fig5}(b) and Fig.~\ref{fig5}(c), realizing a high-Chern-number superconducting state. Comparing with the result of valley-centered pairing in Fig.~\ref{sfig2}, it demonstrates that the superconducting topology depends not only on the chiral pairing symmetry, but also on how the pairing channels are organized among the disconnected Fermi pockets.

\subsection{Pseudovector interpretation of BdG Chern-number evolution}
The different BdG Chern numbers associated with the three representative Fermi-surface geometries can be understood from the pseudovector texture of the low-energy BdG Hamiltonian. For each pairing channel, the effective Hamiltonian can be written in a two-level form:
\begin{equation}
	H_{\mathrm{BdG}}^{\mathrm{eff}}(\mathbf k)	= \mathbf m(\mathbf k)\cdot\boldsymbol{\tau},
\end{equation}
where
\begin{equation}
	\mathbf m(\mathbf k) = \left( {\rm Re}\Delta_{\mathbf k}, -{\rm Im}\Delta_{\mathbf k},
	\xi_{\mathbf k}	\right), \qquad \hat{\mathbf m}	= \frac{\mathbf m}{|\mathbf m|}.
\end{equation}
The corresponding Chern number is determined by the winding of the normalized pseudovector $\hat{\mathbf m}$ in momentum space,
\begin{equation}
	C =	\frac{1}{4\pi} \int \mathrm{d}^{2}k\, \hat{\mathbf m}\cdot
	\left(
	\partial_{k_x}\hat{\mathbf m}
	\times
	\partial_{k_y}\hat{\mathbf m}
	\right).
\end{equation}

In the weak-pairing limit, this pseudovector winding can be understood directly from its projection onto the Fermi surface, as illustrated in Fig.~\ref{fig3}(e--g). For the single-pocket Fermi surface, the $p+ip$ order parameter winds once around the connected Fermi contour, giving a unit contribution to the BdG Chern number, $C_{\mathrm{BdG}}=1$. For the annular Fermi surface, the inner and outer Fermi contours have opposite orientations. Although the pairing phase winds around both contours, their topological contributions have opposite signs and cancel, yielding $C_{\mathrm{BdG}}=0$. In the three-pocket regime, the three disconnected pockets are related by $C_3$ rotational symmetry. Consequently, the three pairing channels possess the same chirality and contribute equally to the BdG topology. Each pocket contributes a unit Chern number, resulting in $C_{\mathrm{BdG}} =3$.

Therefore, the Lifshitz reconstruction changes the way the BdG pseudovector texture is projected onto the Fermi surface, providing an intuitive explanation for the evolution of the superconducting Chern number among the single-pocket, annular, and three-pocket regimes.
\\

\section{Discussion and Conclusion}

By combining a full-lattice Slater-Koster treatment with a BdG calculation, we have constructed a unified description of the displacement-field- and carrier-density-driven evolution of RTG. Near charge neutrality, trigonal warping, layer-antiferromagnetic order, SOC, and the layer-polarization potential cooperate to produce valley-asymmetric and asynchronous gap closings and reopenings. The $K$ and $K'$ valleys invert sequentially, yielding the successive emergence of QAH phases with Chern numbers  $C=3$, 4 and 1. This demonstrates that a single-valley low-energy description neglecting either trigonal warping or inter-valley competition is insufficient for capturing the total Chern-number evolution of the system.

In the high displacement field LPI regime, joint tuning of displacement field and carrier density drives a sequence of Lifshitz transitions that reconstruct the Fermi surface into single-pocket, annular, and three-pocket geometries. The experimentally observed superconducting regimes SC$_1$-SC$_3$ are located close to the calculated Lifshitz-transition boundaries and the associated high DOS regimes. Energy calculations demonstrate that these SC phases favor $p_x+ip_y$  pairing, and support distinct TSC phases with $C_{\mathrm{BdG}}=1$, $0$, and $3$, respectively. Especially, in the SC$_3$ phase with three-pocket surface, the pocket-centered pairing is more stable than the valley-centered pairing within our mean-field treatment. These results demonstrate that the BdG topology depends not only on the chiral pairing symmetry but also on how the pairing channels are organized among disconnected Fermi pockets. The pseudovector analysis provides an intuitive link between Fermi-surface topology and BdG topology: the BdG Chern number is determined by the winding of the BdG pseudspin texture projected onto the Fermi surfaces, with the single pocket (SC$_1$), annular (SC$_2$), and three $C_3$-related pockets (SC$_3$) giving unit, compensated, and triple contributions, respectively.

\begin{acknowledgments}
The authors thank Yi Fan and Jianqi Zhong for illuminating discussions. This work was supported by the National Natural Science Foundation of China (Grant Nos. 12274154, 12404182 and 12674039) and the National Key Research and Development Program of China (Grant No. 2024YFA1611200). The computations were performed on the HPC Platform of Huazhong University of Science and Technology.

\end{acknowledgments}

\section*{Data availability}
There are no publicly available research data or software supporting this manuscript. Requests for further information or data should be sent to the authors.

% ==================== 补充材料 / 附录部分 ====================
%\clearpage
\appendix
%\onecolumngrid

\renewcommand{\theequation}{S\arabic{equation}}
\renewcommand{\thefigure}{S\arabic{figure}}
\renewcommand{\thetable}{S\arabic{table}}
\setcounter{equation}{0}
\setcounter{figure}{0}
\setcounter{table}{0}

%\section*{Supplementary Material}
\section{Displacement-field-driven normal-state band evolution}
\begin{figure*}[h]
	\centering
	\includegraphics[clip,width=0.95\textwidth]{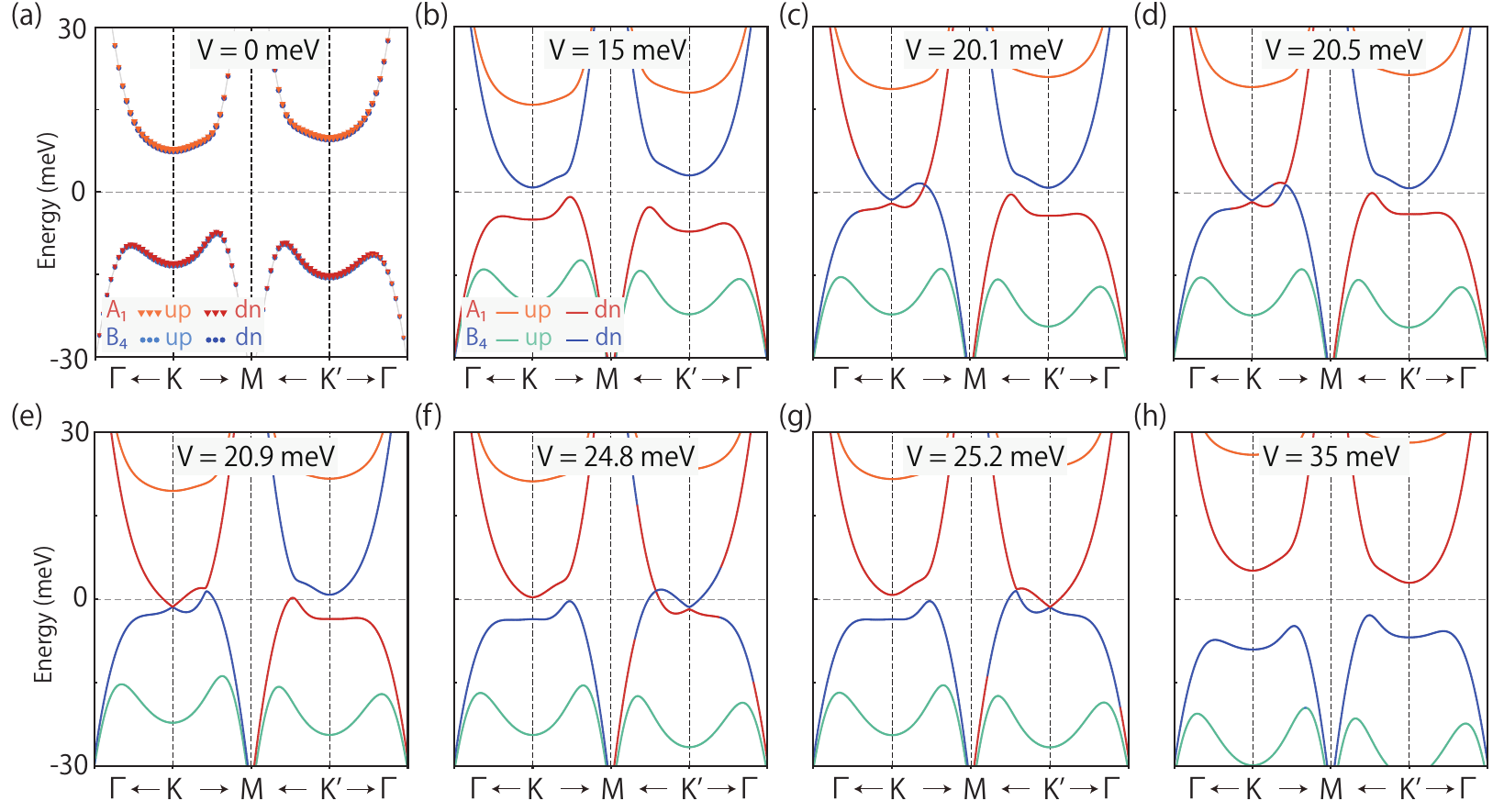}
	\caption{
		\label{sfig1}
		Displacement-field-driven evolution of the spin- and
		layer-resolved normal-state band structure of rhombohedral
		tetralayer graphene.
		The band dispersions are shown along the high-symmetry path
		$\Gamma-K-M-K'-\Gamma$ for representative values of the
		displacement-field-induced outer-layer potential difference:
		(a) $V=0~\mathrm{meV}$,
		(b) $V=15~\mathrm{meV}$,
		(c) $V=20.1~\mathrm{meV}$,
		(d) $V=20.5~\mathrm{meV}$,
		(e) $V=20.9~\mathrm{meV}$,
		(f) $V=24.8~\mathrm{meV}$,
		(g) $V=25.2~\mathrm{meV}$, and
		(h) $V=30~\mathrm{meV}$.
		The colors indicate the dominant spin and outer-layer
		characters of the low-energy bands:
		$A_1\uparrow$ (red),
		$A_1\downarrow$ (blue),
		$B_4\uparrow$ (orange), and
		$B_4\downarrow$ (green).
		At small $V$, the system is in the
		layer-antiferromagnetic insulating regime.
		As $V$ increases, the gaps near the $K$ and $K'$ valleys close
		and reopen at distinct values of $V$, as highlighted by the
		enlarged views around the corresponding valleys.
		Within the full-lattice model, the combined effects of
		trigonal warping, LAF order, SOC, and
		displacement-field-induced inversion-symmetry breaking produce
		this valley-asymmetric band evolution and the associated
		stepwise topological transitions discussed in the main text.
		At sufficiently large $V$, the system enters a
		layer-polarized insulating regime in which the low-energy bands
		acquire pronounced layer and valley polarization.
	}
\end{figure*}

%This Supplementary Material provides additional results supporting the main-text analysis of rhombohedral tetralayer graphene (RTG).
In this appendix, we demonstrate more details about the band evolution with increasing displacement field. Figure~\ref{sfig1} shows the spin- and layer-resolved band dispersions
of $H_0(\mathbf k,V)$ along $\Gamma$--$K$--$M$--$K'$--$\Gamma$ for
representative values of the displacement field potential $V$.
At small $V$ [Figs.~\ref{sfig1}(a) and~\ref{sfig1}(b)], the system is in
the layer-antiferromagnetic regime.
As $V$ increases, trigonal warping causes the gaps near the $K$ and
$K'$ valleys to close and reopen asynchronously.
The three off-center crossings in the $K\downarrow$ sector invert near
$V=20.1~\mathrm{meV}$ [Figs.~\ref{sfig1}(c) and~\ref{sfig1}(d)],
followed by the central $K$-valley crossing near $V=20.85~\mathrm{meV}$
[Fig.~\ref{sfig1}(e)].
An analogous sequence occurs later in the $K'$ valley near
$V=24.8$ and $25.2~\mathrm{meV}$
[Figs.~\ref{sfig1}(f) and~\ref{sfig1}(g)], after which the system
enters the layer-polarized insulating regime
[Fig.~\ref{sfig1}(h)].
These valley-selective inversions underlie the Chern-number sequence
$C=0\rightarrow3\rightarrow4\rightarrow1\rightarrow0$ summarized in
Table~\ref{tab:chern_evolution} and Fig.~\ref{fig2} of the main text.

\section{Valley-centered versus pocket-centered pairing in the three-pocket regime}
%\subsection{Valley-centered versus pocket-centered pairing in the three-pocket regime}
\label{sec:sm_bdg}

\begin{figure}[H]
	\centering
	\includegraphics[clip,width=8.2cm]{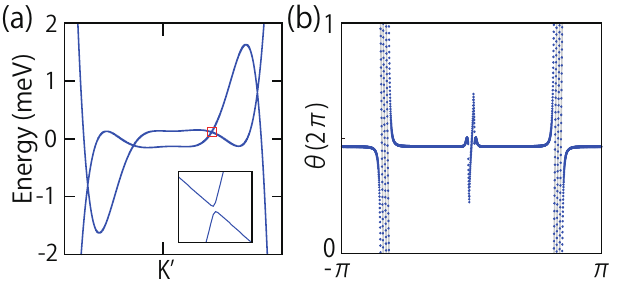}
	\caption{
		\label{sfig2}
		BdG spectrum and Wilson-loop evolution in the three-pocket
		Fermi-surface regime.
		(a) BdG quasiparticle spectrum obtained from valley-centered pairing with $\mathbf Q=2\mathbf K'$.
		(b) Corresponding Wilson-loop phases $\theta/(2\pi)$ of the occupied BdG bands.
		Although the Wilson-loop branches exhibit local variations, they show no net winding.%, corresponding to a vanishing net BdG Chern number.
%		(c) Enlarged views of the multi-$\mathbf Q$ Wilson-loop spectrum shown in Fig.~\ref{fig4}(f).	The three uncompensated windings are resolved more clearly and correspond to the BdG Chern number $C_{\mathrm{BdG}}=3$. The comparison demonstrates that the superconducting topology depends not only on the chiral pairing symmetry, but also on the organization of the finite-momentum pairing channels among the three disconnected Fermi pockets.
	}
\end{figure}

For the three-pocket Fermi surface at $V=141.8~\mathrm{meV}$ and
$\mu=54.37~\mathrm{meV}$, a valley-centered pairing channel
with $\mathbf Q=2\mathbf K'$ yields the BdG spectrum and Wilson loop
in Figs.~\ref{sfig2}(a) and~\ref{sfig2}(b), corresponding to
$C_{\mathrm{BdG}}=0$.
In contrast, the pocket-centered pairing with multi-$\mathbf Q$ construction of the
main text [Eqs.~(\ref{eq:three_pocket_nambu})
and~(\ref{eq:three_pocket_bdg})] produces three uncompensated
Wilson-loop windings, as enlarged in Fig.~\ref{fig5}, giving
$C_{\mathrm{BdG}}=3$.
Thus, for the same chiral $p_x+ip_y$ pairing, the BdG topology depends
on how the finite-momentum pairing channels are organized among the
disconnected pockets.
%The pocket-centered pairing state is also energetically favored, lying lower by about $0.1~\mathrm{meV}$.

\clearpage
%\bibliography{afm_refs}

\end{document}